\documentclass[11pt,a4paper]{article}
\usepackage[T1]{fontenc}
\usepackage[utf8]{inputenc}
\usepackage[english]{babel}
\usepackage{lmodern}
\usepackage{geometry}
\usepackage{amsmath,amssymb,amsthm,mathtools}
\usepackage{booktabs,array,microtype,ragged2e}
\usepackage{setspace}
\usepackage{tikz}
\usetikzlibrary{arrows.meta,positioning}
\usepackage[colorlinks=true,linkcolor=black,urlcolor=black,citecolor=black]{hyperref}
\newtheorem{proposition}{Proposition}
\newtheorem{theorem}{Theorem}
\newtheorem{lemma}{Lemma}
\newtheorem{corollary}{Corollary}

\newcommand{\EE}{\mathbb{E}}
\newcommand{\PP}{\mathbb{P}}
\newcommand{\Rp}{\widetilde R}
\newcommand{\eps}{\widetilde\varepsilon}

\title{\textbf{Grant or Loan?}\\[3pt]\large Allocating Impact Capital under Scarcity}
\author{Christian Jaag\thanks{Swiss Economics, Ottikerstrasse 7, 8006 Z\"urich, Switzerland; Somaha Foundation, Weinbergstrasse 102, 8006 Z\"urich, Switzerland. Correspondence: christian.jaag@somaha-stiftung.ch.}}
\date{20 November 2026}
\begin{document}
\maketitle
\vspace{-3mm}
\begin{abstract}
A purpose-only foundation can finance a recipient with a grant, a subordinated loan, or both, while advancing the same amount of cash. We characterise the choice when a senior lender counts junior debt in a binding total-debt covenant. The resulting reduction in commercial borrowing competes with the mission value of future philanthropic loan recoveries. An exact grant condition distinguishes a binding covenant from unused borrowing headroom: absent a marginal capacity cost or another distortion, a small repayable component dominates a pure grant. Stricter counting reduces current scale at any fixed loan amount but may raise or lower the optimal loan principal, partly because it changes the cash available to repay the foundation. At an interior optimum, stricter counting cannot increase the foundation's maximised mission value even when loan principal increases; the result need not hold at contract boundaries. Executed social-finance agreements motivate the contractual distinction but do not identify a causal effect of junior debt on bank lending. The conclusions are conditional on the lender's underwriting rule, which is specified rather than endogenously derived.
\end{abstract}
\noindent\textbf{Keywords:} philanthropic capital; impact investing; grants; impact loans; commercial co-finance; debt covenants; capital recycling.

\section{Introduction}

A foundation finances a nonprofit housing provider with a fixed contribution. It could transfer the entire amount as a grant, provide a concessionary loan, or combine a grant and a zero-interest loan. Under any of these contracts, the recipient receives the same cash today. What differs is the legal obligation to return part of the funding, and whether the resulting debt affects the recipient's access to bank credit. A loan may make more mission capital available for the foundation's next funding cohort, while a grant may allow the recipient to obtain more commercial finance today.

Executed social-finance contracts make the question concrete. In a Chicago preschool pay-for-success financing, the Pritzker Family Foundation agreed to hold a subordinated programme-related loan alongside senior claims of Goldman Sachs Social Impact Fund and Northern Trust (Pritzker Family Foundation, 2014; Goldman Sachs Social Impact Fund, 2014). Separately, the publicly released Access Growth Fund model documents provide for grants, loans, and combined grant--loan packages for charities and social enterprises (Bates Wells Braithwaite, n.d.). These documents establish the use and availability of different contract forms, not the effect of a marginal junior claim on senior lending.

That additional channel requires evidence on how a senior lender counts debt. A June 2026 corporate credit agreement includes outstanding borrowed principal in a consolidated funded-indebtedness measure used in a total-leverage test (Worthington Steel, 2026). An earlier agreement expressly excludes a category of investor-subordinated debt under stated conditions (Bank of Montreal, 2012). These are general corporate credit contracts, not philanthropic-loan contracts. They document the possible covenant classifications, not the existence of a binding constraint or a causal crowding-out effect in the Chicago or Growth Fund cases. This paper asks what follows when such a rule applies to a purpose-only funder.

The model fixes the foundation's total advance to the recipient and lets it choose the \emph{loan share} of that advance. The remaining share is a grant. A junior claim is repaid only after the commercial creditor. At the same time, a total-debt covenant may count its outstanding principal when determining the bank financing available to the project. The cost of counting the junior claim is a smaller project and less current mission output. The gain is capital that can finance future mission opportunities if the loan is repaid.

We establish a global condition for a pure grant and identify its institutional boundary. If the relevant leverage covenant binds and counts junior debt, a grant may be optimal even when the foundation values returned capital for future projects. If senior borrowing is unaffected by a small junior loan, a grant is dominated at the margin, so long as repayment does not distort borrower effort or mission delivery. A covenant with positive headroom therefore leads to a different contract choice from an equally worded covenant that already binds. This distinction yields observable implications for financial contracts, rather than a universal claim that subordinated debt crowds out private capital.

A second implication concerns the interpretation of observed financing volumes. Stricter recognition of junior debt can cause a foundation to choose a larger loan while commercial borrowing and current project scale decline. Under an interior optimum, this rise in nominal loan principal cannot indicate an increase in the foundation's maximised mission value: the envelope effect of stronger recognition is nonpositive. Thus loan amounts, bank co-financing, realised recoveries and mission outcomes answer different questions. The welfare comparison is deliberately confined to the foundation's specified mission objective; it is neither an estimate of social surplus nor a universal claim when acceptance or funding limits bind.

\paragraph{Relationship to prior work.}
Bulow and Rogoff (2005) and Cordella and Ulku (2007) study grants and loans in sovereign and development finance. Cordella and Ulku already examine the composition of aid given a fixed amount of assistance; holding the contribution fixed is therefore not a novelty claim. Flammer, Giroux, and Heal (2026) study scarce concessional capital, commercial crowding-in, and the allocation of concessional debt, equity, and risk-management instruments. These studies establish both the general scarcity motive and the familiar marginal-cost trade-off. The incremental question here is narrower: how a legally junior claim is counted in an \emph{operative} debt restriction, how unused covenant capacity changes the grant corner, and why greater debt recognition can change expected recovery and the optimal loan amount in opposite directions. The model also supplies a conditional envelope restriction on maximised mission value, clarifying why observed loan volume alone is not a performance measure. The paper offers a conditional contract-level analysis, not a general theory of optimal concessional finance or of endogenous bank covenant design. Donaldson, Gromb, and Piacentino (2020) provide a related account of how creditor rights and pledgeability may constrain other financing.

\section{Institutions, timing, and contracts}
\subsection{Contract evidence and its limits}

The institutional examples identify two distinct margins. The Chicago transaction documents an actual repayment hierarchy, including a subordinated philanthropic claim and two senior claims. Sections 2.1.1 and 2.2 of the Pritzker agreement specify a loan commitment of up to USD 4 million, 5 per cent stated interest, and staged advances. Section 11.27 characterises the loan as a programme-related investment made primarily for charitable purposes, while Section 11.28 incorporates the intercreditor subordination arrangement (Pritzker Family Foundation, 2014). The Goldman Sachs agreement records a senior facility of up to USD 7.5 million and a Northern Trust co-senior facility of up to USD 5.5 million (Goldman Sachs Social Impact Fund, 2014). These are contractual maxima, not measured balances or the causal contribution of one lender to another's credit supply.

The Access materials identify a different, borrower-level contractual margin: a recipient may receive a grant, a loan, or both. The introductory note expressly allows optional combined structures in addition to stand-alone arrangements (Bates Wells Braithwaite, n.d., Sections 1.2 and 2.2). Table~\ref{tab:evidence} records what the source documents establish and what remains a model assumption. We use these examples to make the financing choice concrete, without treating the Chicago outcome-based loan, with its interest and success fees, as a literal instance of our zero-interest baseline.

\begin{table}[htbp]
\centering
\small
\caption{Contract documents and identification limits}
\label{tab:evidence}
\begin{tabular}{@{}>{\RaggedRight\arraybackslash}p{32mm}>{\RaggedRight\arraybackslash}p{49mm}>{\RaggedRight\arraybackslash}p{61mm}@{}}
\toprule
Document & Documented feature & Not established by the source \\
\midrule
Chicago pay-for-success (executed) & Philanthropic junior loan, senior and co-senior loans, contractual ranking & Marginal senior funding, binding debt covenant or a grant counterfactual \\
Access Growth Fund (model forms) & Separate and combined grant and loan instruments for social-purpose borrowers & Executed recipient terms, bank-covenant headroom or causal financing effect \\
\bottomrule
\end{tabular}
\end{table}

\subsection{The financing choice}

The parties are a purpose-only investor, a recipient organisation, and commercial lenders. The investor has already committed $I>0$ to the recipient. It chooses a zero-interest, subordinated loan principal $L\in[0,I]$ and an unconditional grant of $I-L$. The face amount due on the loan at date 1 is also $L$. Thus $L=0$ is a pure grant, $L=I$ is a pure loan, and intermediate values implement mixed finance. Every instrument mix advances exactly $I$ at date 0. A change in $L$ changes the amount legally classified as a loan, not the date-0 amount contributed by the impact investor.

The recipient obtains additional commercial financing $B$ and undertakes purpose-producing activity of scale $x$. Each unit requires $K>0$ of date-0 finance. At date 1 the recipient generates cash. Commercial lenders receive their contractual payment first, the impact investor recovers up to $L$ from the remaining cash, and the recipient keeps the residual. Recovered impact capital is then used to support a subsequent cohort of mission projects. All cash values are measured in present-value units at date 0, so the price of the date-1 repayments includes discounting.

\begin{figure}[htbp]
\centering
\begin{tikzpicture}[>=Latex,font=\small,node distance=12mm]
\tikzstyle{phase}=[draw,rounded corners=2pt,align=center,text width=41mm,minimum height=14mm,inner sep=4pt]
\node[phase] (a) {\textbf{Date 0: Contract}\ $I-L$ grant + $L$ junior loan\\ Total advance $I$};
\node[phase,right=11mm of a] (b) {\textbf{Date 0: Production}\ Bank advances $B$\\ $Kx=I+B$};
\node[phase,right=11mm of b] (c) {\textbf{Date 1: Settlement}\ Bank repaid first\\ Junior recovery $\widetilde R$};
\draw[->,thick] (a)--(b);
\draw[->,thick] (b)--(c);
\node[align=center,below=8mm of c,text width=41mm] (d) {\textbf{Next projects}\\ $E+\widetilde R$ finances later mission};
\draw[->,thick] (c)--(d);
\end{tikzpicture}
\caption{Funding and recovery. The foundation advances a grant $I-L$ and a subordinated loan $L$ at date 0. Only the loan has a date-1 claim; $\widetilde R$ is its realised recovery, with $R=\EE[\widetilde R]$. The next cohort receives other capital $E$ plus recovery.}
\end{figure}
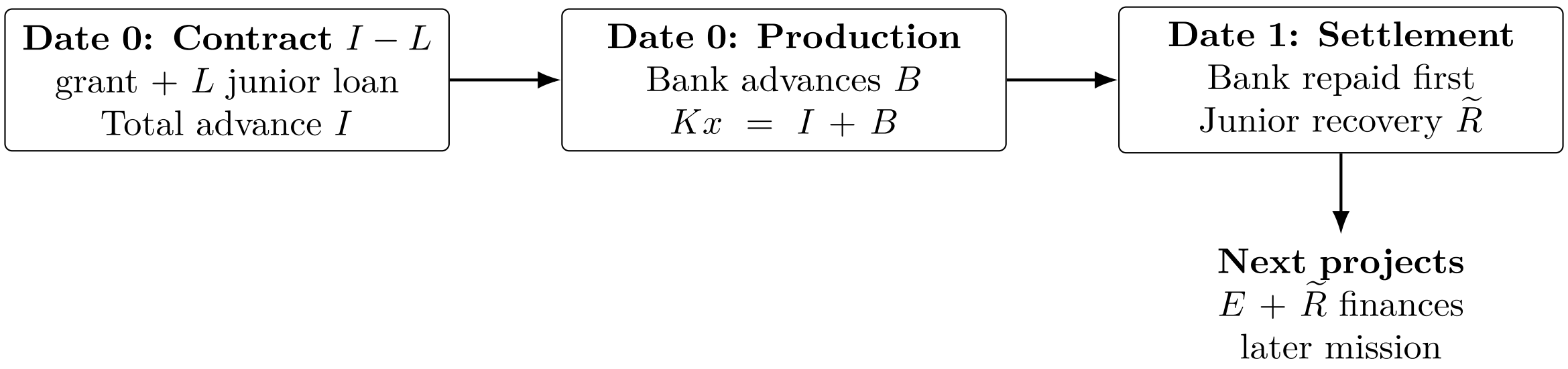

\subsection{A bank's lending limit and the junior claim}

A lender's repayment rank and its debt covenant are separate elements of the financing contract. Consider a total-leverage test that caps \emph{countable funded debt} relative to a projected measure of activity, such as operating cash flow. Let $a>0$ be the permitted countable debt per unit of scale and $b\in[0,1]$ the fraction of the foundation's junior loan principal counted under that test. The contract imposes
\begin{equation}
  B+bL\le ax, \qquad 0<a<c,\quad 0\le b\le 1. \label{eq:covenant}
\end{equation}
Here $B$ is the date-0 value of a senior bank loan, and $c$ is deterministic date-1 cash flow per unit of scale in the same present-value units. The bank is riskless under the baseline assumptions, and interest is absorbed into this normalisation. This does not assume that commercial banks lend at a zero nominal rate. For example, if a debt-to-earnings ceiling is $\lambda$ and projected earnings are $cx$, then $a=\lambda c$. We maintain \emph{full take-up} of the permissible bank advance: the recipient accepts all senior credit that can expand mission-producing activity, and competitive lenders are willing to provide it at zero net present value. This behavioural assumption is not implied by borrower participation alone. A sufficient condition consistent with the recipient payoff defined below is $V'(x)\ge K-c$ over feasible operating scales. Indeed, when the bank advance $B$ increases, scale rises by $1/K$, while the date-1 private financial residual can fall by at most $(K-c)/K$ per additional unit of borrowing. The increase in nonpledgeable value then compensates for that loss. More generally, a recipient whose governing body values mission scale may draw the maximal facility. If full take-up fails, the bank ceiling may be slack because of borrower choice rather than covenant headroom, and the present contract results require a separate endogenous borrowing decision. Under the maintained full-take-up condition, the bank advance is
\begin{equation}
 B=ax-bL. \label{eq:bank}
\end{equation}
A total-funded-debt test that includes the full subordinated principal corresponds to $b=1$. An express exemption for an appropriately subordinated claim corresponds to $b=0$. An intermediate coefficient represents an explicit contractual haircut or eligibility rule; it should not be presumed without contract evidence. The parameter $b$ measures the loan's \emph{covenant classification}, never its repayment seniority. All loans remain legally subordinate in the present model. A separate senior-only test and positive covenant headroom are considered in Section~\ref{sec:headroom}.

The executed Pritzker agreement documents contractual subordination, but it does not report the marginal coefficient $b$ in equation~(\ref{eq:covenant}) or the available headroom in a bank borrowing limit. Likewise, the Access model forms explain how a grant and loan may coexist without identifying an operative bank covenant. The parameter $b$ must therefore be understood as a conditional rule of the hypothetical senior lender, not as a numerical estimate obtained from either source.

The lending constraint specifies an operative debt-incurrence rule, rather than a competitively optimal covenant. A lender may impose contractual or internal debt limits for reasons omitted from this short-horizon model, such as underwriting across stress scenarios, refinancing risk, or covenant standardisation. Those reasons are not independently modelled here. Indeed, because the senior claim is riskless in every state allowed by our baseline assumptions, frictionless risk-based pricing alone would not produce the positive capacity charge. Without a binding contractual restriction, the junior claim would not displace the bank advance at the margin. Thus the grant region is a conditional consequence of the stated credit rule and should not be interpreted as evidence that such a rule is optimal, prevalent among social-finance lenders, or socially efficient.

The financing identity $Kx=I+B$ and the bank limit jointly determine scale:
\begin{equation}
 \Delta\equiv K-a>0,\qquad
 x(L)=\frac{I-bL}{\Delta},\qquad
 x_G\equiv x(0)=\frac{I}{\Delta}.\label{eq:scale}
\end{equation}
Thus $x'(L)=-b/\Delta$. A larger junior promise reduces commercial lending and mission scale when the lender applies a positive debt-capacity charge. If $b=0$, scale is independent of the claim. The domain is restricted to $0\le L\le I$, $B\ge0$, and recipient participation. The next subsection gives the participation condition.

\subsection{Repayment and recipient participation}

At date 1 total cash is $W=(c+\eps)x(L)$, where $\eps\ge0$ is a random cash-flow increment. We assume that its support is bounded by $\overline\varepsilon$ and that $K>c+\overline\varepsilon$. The latter condition makes the project financially constrained within the contractual horizon; mission value and nonpledgeable continuation benefits may remain positive. Since $a<c$ and $B\le ax$, the bank is repaid in full in every state. Only the junior impact claim bears repayment risk. Actual recovery is
\begin{equation}
 \Rp(L,\eps)=\min\{L,\,W-B\},\qquad
 R(L)=\EE[\Rp(L,\eps)].\label{eq:recovery}
\end{equation}
There is no separate payment to the foundation at date 0 beyond its initial $I$ advance. It recovers money only at date 1, after commercial repayment. The expected recycling amount $R(L)$ satisfies $0\le R(L)\le L$, and $R(L)=L$ for sufficiently small promises because post-bank cash is strictly positive even in the lowest state.

A recipient must also accept the contract. Let $V(x)$ be its nonpledgeable continuation benefit, assumed continuously increasing in scale, and let $\bar U$ denote its reservation payoff. The payoff under promise $L$ is
\begin{equation}
 U(L)=V(x(L))+\EE[(W-B-L)_+],\qquad U(L)\ge\bar U.\label{eq:participation}
\end{equation}
We assume the grant is accepted with slack, $U(0)>\bar U$. Bank feasibility, the intrinsic restriction $L\le I$, and recipient participation then define a closed contract interval $[0,\ell]$, with $0<\ell\le I$. The upper boundary may arise from the original funding envelope, a bank limit, or recipient participation. None is imposed as a free-standing technical upper bound.

\begin{lemma}[Recovery and participation]
\label{lem:properties}
Under the conditions above, $R(L)$ is continuous, concave, and nondecreasing in $L$; it is strictly increasing for $b>0$. The recipient payoff $U(L)$ is nonincreasing, and it is strictly decreasing for $b>0$ when $V'(x)>0$. Consequently, the feasible promises form an initial interval whenever a finite upper boundary exists.
\end{lemma}

\section{Scarcity and optimal grant design}
\subsection{Future mission uses of recovered capital}

The provider has no direct preference for financial returns. The recipient's current project produces mission value $H(x)$, where $H'>0$ and $H''<0$. The values of current and subsequent mission activity are expressed in a common present-value purpose metric, with any mission discounting incorporated in $H$ and $F$. At date 1 the provider also has $E\ge0$ of other capital available for a subsequent cohort of projects. Let $F(z)$ be the maximised purpose generated by allocating $z$ to those projects. We assume $F'>0$ and $F''\le0$. If future opportunities consist of projects $j$ with concave purpose functions $f_j$, for instance, this value function can be written as
\begin{equation}
 F(z)=\max_{\{z_j\ge0\}:\,\sum_j z_j\le z}\sum_j f_j(z_j).
 \label{eq:portfolio}
\end{equation}
The multiplier on the resource constraint is $F'(z)$ whenever the value function is differentiable. Thus capital scarcity is the marginal purpose value of resources available for \emph{future} investments. Recoveries are not counted as date-0 cash available to the initial recipient. This timing avoids treating a repayment that arrives at date 1 as though it could simultaneously finance a project at date 0. The future budget depends on the \emph{realised} recovery $\widetilde R$, so purpose value is averaged across cash-flow states. This distinction is material when $F$ is strictly concave.

The complete choice problem is
\begin{equation}
 \max_{0\le L\le\ell}\; J(L;E)=H(x(L))+\EE\left[F\bigl(E+\Rp(L,\eps)\bigr)\right].
 \label{eq:problem}
\end{equation}
The grant has value $J(0;E)=H(x_G)+F(E)$. Its alternative is a junior repayment promise, with commercial finance, recipient participation, and repayment by state already determined by equations (\ref{eq:bank})--(\ref{eq:participation}). The linear special case $F(z)=\kappa z$ recovers the familiar constant shadow value $\kappa$ and an objective equivalent to $H(x(L))+\kappa R(L)$. If a large foundation perfectly pools recovery risk, it may instead evaluate $F(E+R(L))$; the grant threshold below is unchanged.

\subsection{A global grant condition}

\begin{theorem}[Exact grant threshold]
\label{th:grant}
Suppose $H$ is increasing and strictly concave, $F$ is increasing and concave, and a small junior claim is feasible and fully repaid. Define the marginal value of future capital at the grant by $\kappa_0=F'(E)$. Then a grant is globally optimal if and only if
\begin{equation}
 \kappa_0\le\frac{b}{\Delta}H'(x_G).\label{eq:threshold}
\end{equation}
For $b>0$ the grant is the unique optimum whenever the inequality holds. If $b=0$ and $\kappa_0>0$, the grant is strictly suboptimal; some positive junior promise increases mission value. An optimum exists on the feasible interval in all cases.
\end{theorem}

The condition compares quantities with the same units. At a grant, one additional dollar of junior repayment promise releases one expected dollar for later use. But if $b>0$ it reduces current activity by $b/\Delta$, with a marginal mission cost of $H'(x_G)b/\Delta$. A grant is preferred if the latter exceeds the marginal purpose value of recycled funds.

The condition is \emph{global}, not merely the sign of a first derivative. Its logic relies on the loan's financing footprint being at least linear in its face amount, expected repayment never exceeding the face claim, and concavity of current and subsequent mission value. An arbitrarily small fully repayable claim makes the bound exact. The proof is in Appendix A.

\begin{proposition}[Comparative statics of the recycling motive]
\label{prop:scarcity}
Assume $b>0$ and that $H$ and $F$ are strictly concave. Then the optimal repayment promise is unique. Lower available capital $E$ for subsequent projects weakly increases the optimal promise and its expected recovery. If $F$ is strictly concave over the relevant range, lower $E$ also increases the marginal value of recycling at every fixed contract.
\end{proposition}

The proposition gives a clean interpretation of scarcity. A foundation may have a mission-only mandate and still select a loan when its future opportunities are unusually valuable relative to its available funds. Endowment size is relevant through the shadow value of future purpose capital. A larger portfolio or endowment need not imply a preference for grants without an accompanying change in available next-period resources or opportunities.

\subsection{Interior contracts and the nature of the trade-off}

At differentiable, interior promises, the optimum satisfies
\begin{equation}
 \frac{b}{\Delta}H'(x(L))
 =\EE\left[F'(E+\Rp(L,\eps))\,\frac{\partial\Rp(L,\eps)}{\partial L}\right].\label{eq:foc}
\end{equation}
The left side is the marginal current mission loss from a larger face claim. The right side is the expected marginal future mission gain, accounting for both recovery risk and the diminishing purpose return to funds available in each realised state. With $b>0$, $H$ strictly concave, and statewise repayment concave, the objective is strictly concave, so the first-order condition characterises the unique interior optimum. If the optimal derivative remains positive at the largest accepted promise, the borrower participation or bank-feasibility boundary binds.

The organisational form of the recipient enters through acceptance and through the economic relevance of its nonpledgeable value. A commercial firm can optimally receive a grant if the reduction in external financing caused by a junior claim outweighs recycling. An ownerless recipient can optimally receive a loan if its current financing capacity is little affected and the future mission value of repaid capital is high. Legal status alone does not determine the answer.

\section{What does the result depend on?}
\subsection{A sharp limit: lending against the senior claim alone}

Legal subordination does not automatically impair a bank's position. Suppose commercial lenders lend entirely against the senior claim and do not apply a total-leverage covenant. The junior lender receives only the residual after the bank, and its promised face amount does not reduce the bank's rights. In the baseline underwriting rule, this is $b=0$. Equations (\ref{eq:scale}) and (\ref{eq:recovery}) imply that a small junior loan preserves current mission scale and returns positive funds in expectation. Therefore a grant cannot be optimal when $F'(E)>0$ and recipient participation is slack.

This is an economic boundary, not a technical exception. To obtain a positive optimal-grant region with a fully junior loan, the model needs a positive capacity charge, an incentive effect on the recipient, or another channel through which repayment sacrifices mission value. A regression of commercial investment on the legal existence of an impact loan would not, by itself, establish any such channel.

\subsection{Covenant headroom and the pure-grant corner}
\label{sec:headroom}

Real contracts may impose more than one financing test. Suppose a senior-only test limits bank debt to $B\le ax$, while a total-debt test permits an additional amount $h\ge0$ of countable borrowing: $B+bL\le ax+h$. The bank chooses its maximum permissible advance. Both tests together imply
\begin{equation}
 B=ax-(bL-h)_+,\qquad
 x_h(L)=\frac{I-(bL-h)_+}{\Delta}, \qquad (z)_+=\max\{z,0\}.\label{eq:headroom}
\end{equation}
The headroom $h$ is measured in units of counted debt. At a grant, it represents the amount by which the total-debt ceiling exceeds the effective senior-only ceiling. The total-debt test starts to constrain borrowing only once the counted junior principal exceeds this slack.

\begin{proposition}[The effect of covenant headroom]
\label{prop:headroom}
Assume the grant is acceptable with slack, and $F'(E)>0$. If $h>0$ or $b=0$, every sufficiently small positive junior-loan allocation preserves bank borrowing and current project scale and is fully repaid. Hence a pure grant is strictly suboptimal. If $h=0$ and $b>0$, and the other conditions of Theorem~\ref{th:grant} hold, a pure grant is optimal exactly when
\begin{equation}
 F'(E)\le \frac{b}{\Delta}H'(x_G).\label{eq:headroom_threshold}
\end{equation}
\end{proposition}

This distinction is stronger than an assertion that junior debt may enter a leverage ratio. \emph{An operative, binding test is required for the loan to displace commercial funds at the margin.} A lender may define total indebtedness broadly yet have unused headroom. Conversely, a bank may count all debt in a binding covenant, making the smallest junior-loan allocation costly to present activity. Comparing legal debt definitions without checking actual borrowing headroom can therefore misclassify which side of the grant--loan frontier a recipient occupies.

\subsection{Debt recognition and the optimal loan can move in opposite directions}
\label{sec:ambiguity}

The bank's classification of a junior loan changes two margins. For a given $L>0$, an increase in $b$ lowers scale because $\partial x/\partial b=-L/\Delta$. But the bank also advances less and, in a state with incomplete junior recovery, leaves more of the remaining date-1 cash for the foundation. Define $q(\varepsilon)=c+\varepsilon-a\in(0,\Delta)$. Equations~(\ref{eq:scale})--(\ref{eq:recovery}) imply
\begin{equation}
 Y(L,\varepsilon;b)=\frac{q(\varepsilon)I}{\Delta}
 +bL\left(1-\frac{q(\varepsilon)}{\Delta}\right),
 \qquad \widetilde R=\min\{L,Y\}.
 \label{eq:recognition_cash}
\end{equation}
Thus, in states where the claim is incompletely recovered, its realised recovery increases with $b$ at a fixed promised amount. The effect on the optimal contract cannot be inferred from scale alone.

\begin{proposition}[Ambiguous effect of debt recognition on the loan share]
\label{prop:ambiguous}
For any fixed positive $L$ that remains feasible under both covenant classifications, a higher $b$ reduces project scale and weakly raises recovery, strictly where positive-probability recovery shortfalls occur. Nevertheless, across admissible economies the optimal loan principal $L^*(b)$ may either increase or decrease with $b$. Both possibilities arise with a fixed contribution, bank feasibility, and recipient participation; they remain possible with strictly concave current mission value.
\end{proposition}

This comparative-static ambiguity is useful for empirical interpretation. A more restrictive covenant need not correspond to a smaller observed impact loan: the reduced senior advance leaves more cash available for junior repayment, even though current project scale falls. Loan shares alone cannot identify either additional commercial finance or the contribution to mission value. Proposition~\ref{prop:ambiguous} does not assert that counting junior debt improves overall mission value. The sign ambiguity is demonstrated by a transparent model construction; it is not evidence about typical contract responses in observed social-finance transactions.

\subsection{Loan volume and maximised mission value}
\label{sec:value}

An observed increase in philanthropic loan principal can be misleading about the quality of the financing arrangement. At fixed $L$, tighter recognition lowers present mission scale and can improve recovery in default states. The foundation chooses $L$ to balance those effects. The optimised \emph{mission value} obeys a sharper local restriction when its choice is unconstrained.

\begin{corollary}[Loan volume and mission value at an interior optimum]
\label{cor:value}
Fix $b\in(0,1)$ and let $L^*(b)>0$ uniquely maximise problem~(\ref{eq:problem}). Assume that $L^*(b)<I$, that the bank-financing and recipient-participation constraints are slack there, and that these constraints remain locally nonbinding under small changes in $b$. Let $J^*(b)=J(L^*(b),b;E)$. If no state has $Y(L^*(b),\varepsilon;b)=L^*(b)$ with positive probability, then
\begin{equation}
 \frac{dJ^*(b)}{db}=-\frac{L^*(b)}{b}\,
 \EE\!\left[F'\!\left(E+\Rp\right)
 \mathbf 1_{\{Y(L^*,\eps;b)>L^*\}}\right]\le0.
 \label{eq:value_envelope}
\end{equation}
The inequality is strict when the junior promise is fully recovered with positive probability. If repayment has an atom at the boundary $Y=L^*$, the corresponding one-sided derivatives of $J^*$ are still nonpositive under the stated local slackness conditions. The conclusion does not require the optimal loan principal to fall as $b$ increases.
\end{corollary}

The result separates a \emph{financing quantity} from an \emph{objective value}. The derivative is zero if no state has full recovery and strictly negative if full recovery occurs with positive probability. Even where the foundation chooses more repayable capital as junior-debt recognition tightens, that adjustment cannot improve maximised mission value at a locally unconstrained interior solution. In the deterministic construction underlying Proposition~\ref{prop:ambiguous}, loan principal increases along an interior kink optimum while maximised mission value falls; that example is covered by the one-sided extension in Corollary~\ref{cor:value}. This conditional envelope restriction is a decision-quality diagnostic, not a measure of aggregate welfare. Its mathematical content is a consequence of the specified recovery waterfall and the foundation's first-order condition, rather than a general result about all lending contracts.

The interior qualification is economically substantive. When the loan envelope $L\le I$, recipient participation, or bank feasibility binds, tighter recognition may raise the foundation's objective through improved junior recoveries. Appendix~A gives a feasible boundary counterexample. Consequently, the corollary offers a conditional diagnostic, not a universal ranking of alternative lending regimes. Empirical work must observe the actual loan envelope, recipient acceptance and bank headroom before applying it. It also must distinguish the maximised objective of the purpose-only foundation from social welfare that may include private benefits and other external effects.

\subsection{Robustness to nonlinear underwriting}

A linear debt-capacity charge is convenient but not necessary for the grant threshold. Replace equation (\ref{eq:bank}) with
\begin{equation}
 B=ax-\psi(L),\quad \psi(0)=0,\quad \psi(L)\ge0,
 \qquad x(L)=\frac{I-\psi(L)}{\Delta}.
 \label{eq:nonlinear}
\end{equation}
The following extension preserves a global threshold without assuming that recovery is concave.

\begin{proposition}[Convex underwriting penalties]
\label{prop:nonlinear}
Assume that $\psi$ is increasing and convex, is right-differentiable at zero, and that a small claim is feasible and fully recovered. Keep the concave mission functions and the repayment bound $0\le R(L)\le L$. Then the grant is globally optimal if and only if
\begin{equation}
 F'(E)\le\frac{\psi'_+(0)}{\Delta}H'(x_G).
 \label{eq:nonlinear_threshold}
\end{equation}
\end{proposition}

The qualifier ``convex'' matters. An underwriting charge that is steep for small claims but saturates for larger ones can make a grant \emph{locally} attractive and a large loan \emph{globally} preferable. Appendix B gives a transparent counterexample. A local first-order condition should therefore not be advertised as a global optimality rule when the lender's treatment of junior debt is left unrestricted.

\subsection{An alternative mission channel: borrower effort}

The economic case for grants need not depend exclusively on bank covenants. Consider a separate, deliberately simple success-effort environment with no bank footprint. The borrower chooses success probability $e\in(0,1)$, enjoys residual private cash $v-L>0$ in the successful state, and incurs effort cost $e^2/(2\alpha)$, where $\alpha>0$. The borrower then chooses $e(L)=\alpha(v-L)$, provided the solution is interior. Suppose each success generates mission value $h>0$ and the foundation recovers $L$ only in the successful state. Current mission is $he(L)$ and recovery is $e(L)L$.

For a linear future mission value $F(z)=\kappa z$, the foundation maximises
\begin{equation}
 h\alpha(v-L)+\kappa\alpha(v-L)L.
 \label{eq:effort}
\end{equation}
For an admissible interval of promises on which $0<e(L)<1$ and $L<v/2$, a grant is globally optimal exactly when $\kappa\le h/v$. A small loan reduces borrower effort immediately, even though commercial lending is unaffected. This example supports the general economic logic of mission loss versus recycled capital. It is a different mechanism from the central underwriting model and should not be presented as evidence that a junior debt covenant actually binds.

\section{Why seniority belongs in a separate extension}

The baseline loan is legally junior. A priority choice adds a distinct question: who receives cash in default? Let $s\in[0,1]$ denote the share of a promised impact claim $L$ that ranks ahead of commercial debt with face amount $D$. The remaining $(1-s)L$ is junior. In an arbitrary cash-flow state with total cash $W$, the repayment waterfall is
\begin{align}
 \text{senior impact payment:}\quad & S=\min\{sL,W\},\label{eq:senior}\\
 \text{commercial payment:}\quad & P_B=\min\{D,(W-S)_+\},\label{eq:bankpayment}\\
 \text{junior impact payment:}\quad & J=\min\{(1-s)L,(W-S-P_B)_+\}.\label{eq:junior}
\end{align}
The impact provider recovers $S+J$. These equations determine legal distribution of cash. Separately, commercial lenders decide what to advance at date 0. Under competitive risk-neutral pricing without a binding covenant, for example, their advance would satisfy $B=\EE[P_B]$ after discounting, together with the financing identity $Kx=I+B$. Here the face claim $D$ must be distinguished from the bank's advance $B$ if bank repayment is risky.

The previous manuscript combined a priority choice with an effective-financing-footprint parameter. That is legitimate as a \emph{specified underwriting rule}, but an assumed dependence on seniority cannot establish a generally valid priority-ordering theorem. When seniority changes the commercial lender's actual recovery, the price of the bank loan, project scale, and recipient participation must be determined jointly. Depending on the creditor-pricing regime and the borrower's incentives, a ``junior-first'' design may or may not be optimal. We therefore keep seniority outside the baseline theorem and avoid an unsupported universal sequencing claim.

\section{Empirical implications and scope}

The relevant empirical objects can be read from contracts and credit files rather than inferred from the label ``impact loan.'' For a fixed gross mission commitment $I$, a useful file would record the date-0 grant component $I-L$, the subordinated loan principal $L$, the bank's advance $B$, the definitions of countable debt in every binding ratio, the available headroom $h$, the cash-flow priority at date 1, and realised subsequent recoveries. The relevant bank restriction may be a total leverage ratio, a debt-incurrence test, or a negotiated borrowing-base rule. Each requires its own empirical classification.

The public record now permits a more focused empirical illustration. The executed Chicago agreements identify separate senior and philanthropic junior claims, their relative priority, staged advances, and the outcome-related repayment arrangements (Pritzker Family Foundation, 2014; Goldman Sachs Social Impact Fund, 2014). They provide a suitable starting point for coding \emph{legal seniority}, but not for recovering the counterfactual bank advance or the marginal debt-covenant charge. The Access Growth Fund templates offer contractual language for a grant, a loan, or a combination of the two; because they are model documents, they do not reveal the borrower-specific loan share or the level of credit headroom (Bates Wells Braithwaite, n.d.).

For the separate \emph{debt-classification} margin, the Worthington Steel credit agreement dated 25 June 2026 defines funded indebtedness to include outstanding borrowed principal and uses that definition in a consolidated total-leverage ratio (Worthington Steel, 2026). A Bank of Montreal credit agreement with Tucows.com Co. excludes investor subordinated debt from total funded debt under specified restrictions (Bank of Montreal, 2012). The latter examples establish contractual variation in general business lending, but no claim is made that those provisions governed the Chicago transaction or Growth Fund recipients. Identifying $b$ and $h$ in social finance would require the applicable bank covenant, covenant calculations and actual borrowing position.

The model yields three qualitative predictions, with an additional caution for comparisons across covenant regimes. First, for an otherwise comparable recipient with a binding total-debt test, more expected mission value from later opportunities makes a larger loan component more attractive. Second, a contractual exemption for a fully subordinated loan or positive total-debt headroom makes a pure grant harder to justify by bank crowding-out alone. Third, differences between legal seniority and the definition of counted indebtedness can explain why formally similar junior claims generate different bank capacity. However, Proposition~\ref{prop:ambiguous} shows that a tighter recognition rule may raise the loan principal chosen by the foundation because recoveries become more secure. Hence the nominal loan share need not be monotone in covenant stringency. Corollary~\ref{cor:value} adds a sharper distinction: even when loan principal rises as recognition tightens, the foundation's maximised mission value weakly falls along an interior, locally unconstrained choice. An observed loan increase is therefore insufficient evidence of a more effective capital-allocation decision. The empirical distinction is between a zero \emph{marginal} capacity charge and a positive one, rather than between legally senior and legally junior financing.

A direct test would reconstruct the binding test from redacted credit agreements for recipients that receive both grants and concessionary loans. Besides loan and grant principal, an informative comparison would record senior advances, covenant headroom, realised junior recoveries, current mission output, and the subsequent deployment of returned mission funds. The relevant variation is not merely observed loan balances: selection into loans and the bank's choice of covenants are endogenous. An identification design would need comparable recipients, exogenous shifts in covenant treatment or headroom, and evidence about next-period mission opportunities. Simple correlations between grant status, leverage and social outcomes would not identify the proposed mechanism. Contract documents demonstrate feasible instrument structures, but their existence alone does not identify the resulting causal effect on commercial finance.

The paper addresses the choice of repayment rights under a fixed contribution and fixed governance arrangements. It does not study the production of information or control rights, the broader equilibrium determinants of additionality, or incentive-based verification of mission impact. These questions are distinct from the present covenant-recycling channel.

\section{Conclusion}

A fixed philanthropic commitment can be provided as a grant, a loan, or a combination. A loan preserves capital for later mission activities if repaid. Its immediate cost depends on whether lenders count subordinated principal in a binding restriction on commercial borrowing. These two effects generate an exact grant condition in a tractable model with uncertain recovery and concave mission returns across funding cohorts. The condition has empirical content only when the relevant bank limit and its treatment of junior principal can be observed or credibly specified.

The published Chicago and Access documents demonstrate that these financing forms and creditor distinctions are contractually meaningful. Their evidential role is descriptive: neither a legal subordination clause nor a model grant-and-loan agreement identifies a binding debt limit or the amount of commercial funding displaced.

The central institutional insight is a boundary result. Junior debt need not displace commercial finance merely because it has a repayment obligation. An operative, binding total-debt test that includes junior principal can create such a cost. If the test excludes the subordinated loan, or has sufficient headroom for a marginal loan, a small repayable component initially preserves current activity while providing future mission resources. This distinction can be investigated with actual credit files and should be central to any applied interpretation of grant-versus-loan policy. Higher recognition of junior principal has an additional ambiguous intensive-margin effect: it restricts bank finance while potentially raising junior recoveries. At an interior contract, however, the foundation's maximised mission value cannot rise from tighter recognition even when its optimally chosen loan principal rises. This mission-value comparison may reverse at a binding funding limit, and it should not be extrapolated to aggregate social welfare.

The theoretical contribution is conditional. The exact threshold follows from concavity and a specified credit rule; the additional loan-share ambiguity and interior mission-value result follow from the cash-flow waterfall and the foundation's optimisation, not from an estimated causal effect. The model does not derive an efficient covenant from optimal bank contracting, establish an independent welfare ranking of alternative credit limits, or imply a universal ranking of creditor priorities. Further research could endogenise covenant negotiation, borrower incentives, and bank risk. The results should be used to evaluate financing choices within a stated contractual environment, rather than to infer that tightening an existing debt covenant is good or bad policy in general.

\appendix
\section{Proofs of the core results}
\subsection{Properties of recovery and participation}
\begin{proof}[Proof of Lemma \ref{lem:properties}]
Write $q(\eps)=c+\eps-a$ and recall $\Delta=K-a$. By assumption $0<q(\eps)<\Delta$. After the bank is paid, cash available to the junior investor equals
\begin{equation}
 Y(L,\eps)=W-B=q(\eps)\frac{I-bL}{\Delta}+bL.
 \label{eq:Y}
\end{equation}
For a given cash state,
\[
 \frac{\partial Y(L,\eps)}{\partial L}=b\left(1-\frac{q(\eps)}{\Delta}\right)\in[0,b)<1.
\]
Actual repayment $\Rp(L,\eps)=\min\{L,Y(L,\eps)\}$ is the minimum of two affine increasing functions of $L$. Hence it is continuous, concave, and nondecreasing. It is strictly increasing when $b>0$ because both slopes are then positive. Expectations preserve these properties. The recipient retains
\[
 U(L)=V(x(L))+\EE[(Y(L,\eps)-L)_+].
\]
The first term is nonincreasing in $L$, strictly when $b>0$ and $V'>0$. The second is nonincreasing because $Y'(L,\eps)<1$ in every state. The feasible contracts therefore form an interval starting at zero as long as the grant is acceptable and an upper bound exists.\qedhere
\end{proof}

\subsection{The exact global grant threshold}
\begin{proof}[Proof of Theorem \ref{th:grant}]
For every feasible positive promise, the financing identity gives $x_G-x(L)=bL/\Delta$. Since $H$ is increasing and concave,
\begin{equation}
 H(x_G)-H(x(L))\ge H'(x_G)\frac{bL}{\Delta}
 \ge H'(x_G)\frac{bR(L)}{\Delta}.
 \label{eq:global_loss}
\end{equation}
The second inequality uses $R(L)\le L$. Concavity of $F$ yields
\begin{equation}
 \EE[F(E+\Rp(L,\eps))]-F(E)\le F'(E)R(L).\label{eq:future_gain}
\end{equation}
Therefore
\[
 J(L;E)-J(0;E)\le \left[F'(E)-\frac{b}{\Delta}H'(x_G)\right]R(L).
\]
The condition in equation (\ref{eq:threshold}) is sufficient for the grant to be optimal. If $b>0$ and $H$ is strictly concave, equation (\ref{eq:global_loss}) is strict for any $L>0$, and the grant is uniquely optimal. Conversely, grant acceptance has slack and $Y(0,\eps)>0$ in all states, so sufficiently small promises satisfy $R(L)=L$. Differentiating $J(L;E)$ from the right at zero gives
\[
 J'_+(0;E)=-\frac{b}{\Delta}H'(x_G)+F'(E).
\]
If the proposed condition fails, a sufficiently small feasible loan improves the objective. When $b=0$ and $F'(E)>0$ this improvement is strict. Continuity and compactness establish the existence of an optimum.\qedhere
\end{proof}

\subsection{Monotonicity with respect to future funds}
\begin{proof}[Proof of Proposition \ref{prop:scarcity}]
By the statewise argument in Lemma \ref{lem:properties}, $\Rp(L,\eps)$ is concave and increasing for every cash-flow state. Hence $\EE[F(E+\Rp(L,\eps))]$ is concave in $L$ because $F$ is increasing and concave. With $b>0$, $H((I-bL)/\Delta)$ is strictly concave, so the objective has a unique maximiser on the feasible interval. For $E_1<E_2$ and $L_1<L_2$, concavity of $F$ implies
\[
 F(E_1+\Rp(L_2,\eps))-F(E_1+\Rp(L_1,\eps))\ge
 F(E_2+\Rp(L_2,\eps))-F(E_2+\Rp(L_1,\eps)).
\]
The inequality holds state by state and therefore in expectation. The return to increasing $L$ is at least as great when $E$ is lower. Standard monotone-comparative-statics reasoning, or adding the two optimality inequalities, shows that $L^*(E_1)\ge L^*(E_2)$. Since $R$ is increasing, the same order holds for expected repayments. The final statement follows from decreasing marginal returns, $F''\le0$, strict wherever $F''<0$.\qedhere
\end{proof}

\subsection{Proof of the covenant-headroom result}
\begin{proof}[Proof of Proposition~\ref{prop:headroom}]
If $h>0$ and $b>0$, then for every $L\in(0,\min\{h/b,\ell\})$ the bank-capacity charge $(bL-h)_+$ vanishes. If $b=0$, it vanishes for all feasible $L$ regardless of $h$. Hence $x_h(L)=x_G$ and $B=ax_G$ for all such small promises. The bank is repaid from deterministic cash, and since $(c-a)x_G>0$, any sufficiently small junior claim is recovered in full in every state. Current mission value is unchanged, while $F(E+L)>F(E)$ for sufficiently small $L>0$ because $F'(E)>0$. Thus the grant is strictly dominated. If $h=0$ and $b>0$, equation (\ref{eq:headroom}) reduces to the bank-capacity charge in equation (\ref{eq:bank}), and Theorem~\ref{th:grant} applies directly.\qedhere
\end{proof}

\subsection{Proof and construction for ambiguous loan-share responses}
\begin{proof}[Proof of Proposition~\ref{prop:ambiguous}]
For fixed $L>0$, equation~(\ref{eq:scale}) gives $\partial x/\partial b=-L/\Delta<0$. Equation~(\ref{eq:recognition_cash}) gives $\partial Y/\partial b=L(1-q/\Delta)>0$. The minimum of $L$ and $Y$ is consequently weakly increasing in $b$, with strict increases in states where $Y<L$.

To establish that the optimal loan can move in either direction, consider a deterministic cash state, $q=c-a\in(0,\Delta)$, and temporarily take $H(x)=h x$ and $F(z)=\kappa z$, with $h,\kappa>0$. Let $A=qI/\Delta$ and $r=q/\Delta\in(0,1)$. Recovery is
\[
 R(L;b)=\min\{L,\;A+b(1-r)L\}.
\]
The repayment branches meet at $L_c(b)=A/[1-b(1-r)]$, which is strictly increasing in $b$. Choose two recognition coefficients $0<b_1<b_2<\min\{1,a/c\}$, so that $L_c(b_j)<I$ and the bank advance remains positive at both kinks. Set the recipient's reservation value sufficiently low to keep these contracts admissible.

For $L<L_c(b)$, the objective slope is $\kappa-hb/\Delta$; for $L>L_c(b)$, it is $b[\kappa(1-r)-h/\Delta]$. If
\[
 \frac{hb_2}{\Delta}<\kappa<\frac{h}{\Delta(1-r)},
\]
the objective rises up to $L_c(b)$ and falls thereafter for either $b=b_1$ or $b=b_2$. Hence $L^*(b_j)=L_c(b_j)$ and the optimal principal increases with $b$. Conversely, if
\[
 \frac{hb_1}{\Delta}<\kappa<\frac{hb_2}{\Delta},
\]
then the optimum at $b_1$ is positive, while at $b_2$ the grant is optimal by the exact grant condition. The strict inequalities persist under sufficiently small strictly concave increasing perturbations of $H$ on the feasible scale range. Thus both signs occur with the paper's concavity conditions.\qedhere
\end{proof}

\subsection{Proof of the interior mission-value result}
\begin{proof}[Proof of Corollary~\ref{cor:value}]
For each cash-flow state, put $q=c+\varepsilon-a$ and $t(\varepsilon)=1-q/\Delta\in(0,1)$. Equation~(\ref{eq:recognition_cash}) gives
\[
 Y=\frac{qI}{\Delta}+bLt,\qquad
 Y_L=bt,\qquad Y_b=Lt.
\]
Denote states of full recovery by $\mathcal F=\{Y>L\}$, states of partial recovery by $\mathcal S=\{Y<L\}$, and ties by $\mathcal T=\{Y=L\}$. If $\PP(\mathcal T)=0$, the two partial derivatives of the foundation's objective at $(L^*,b)$ are
\begin{align*}
 J_L &=-\frac{b}{\Delta}H'(x)
 +\EE\!\left[F'(E+\Rp)\bigl(\mathbf 1_{\mathcal F}+bt\mathbf 1_{\mathcal S}\bigr)\right],\\
 J_b &=-\frac{L}{\Delta}H'(x)
 +L\EE\!\left[F'(E+\Rp)t\mathbf 1_{\mathcal S}\right].
\end{align*}
At an interior optimum $J_L=0$. Eliminating $H'(x)$ yields
\[
 J_b=\frac{L}{b}\left\{J_L-
 \EE\!\left[F'(E+\Rp)\mathbf 1_{\mathcal F}\right]\right\}
 =-\frac{L}{b}\EE\!\left[F'(E+\Rp)\mathbf 1_{\mathcal F}\right]\le0.
\]
The envelope theorem gives $dJ^*/db=J_b$ because the optimum is locally unconstrained. The inequality is strict when $\PP(\mathcal F)>0$, since $F'>0$ and $L>0$.

For completeness, ties do not overturn the weak sign. At an interior optimum the right derivative in the loan amount obeys
\[
 J_L^+=-\frac{b}{\Delta}H'(x)
 +\EE\!\left[F'(E+\Rp)
 (\mathbf 1_{\mathcal F}+bt\mathbf 1_{\mathcal S\cup\mathcal T})\right]\le0.
\]
The left derivative of $J$ in $b$, holding $L$ fixed, is
\[
 J_b^-=-\frac{L}{\Delta}H'(x)
 +L\EE\!\left[F'(E+\Rp)t\mathbf 1_{\mathcal S\cup\mathcal T}\right]
 =\frac{L}{b}\left\{J_L^+-\EE\!\left[F'(E+\Rp)\mathbf 1_{\mathcal F}\right]\right\}\le0.
\]
The right derivative is $J_b^+=J_b^- -L\EE[F'(E+\Rp)t\mathbf 1_{\mathcal T}]\le0$. Uniqueness of the optimum and local slackness of the constraints permit the one-sided envelope argument. Thus both one-sided derivatives of $J^*$ are nonpositive.
\end{proof}

\paragraph{Why the boundary qualifier cannot be removed.}
The interior result does not apply when the maximum permitted loan principal binds. Consider deterministic cash flow, $I>0$, $q=c-a\in(0,\Delta)$ and $r=q/\Delta\in(0,1)$. Let $H(x)=h_0x$, $F(z)=\kappa z$ with $h_0,\kappa>0$, and $0<b<a/K$. Choose the reservation payoff so that participation is slack for $0\le L\le I$. Since $B=(aI-bKL)/\Delta\ge0$, every $L\le I$ satisfies bank feasibility. Suppose $\kappa(1-r)>h_0/\Delta$. On the fully recovered branch, $J_L=\kappa-bh_0/\Delta>0$; on the incompletely recovered branch, $J_L=b[\kappa(1-r)-h_0/\Delta]>0$. Hence $L^*=I$. At that boundary the loan is incompletely repaid and
\[
 \frac{dJ^*}{db}=I\left[\kappa(1-r)-\frac{h_0}{\Delta}\right]>0,
 \qquad \frac{dx(I)}{db}=-\frac{I}{\Delta}<0.
\]
Thus tighter recognition can increase the foundation's maximised objective when the contractual loan limit binds, despite reducing present mission scale. The strict inequalities survive a sufficiently small strictly concave perturbation of $H$. This is a mathematical admissibility example, not an estimated response in the social-finance sector.

\section{Nonlinear underwriting and a counterexample}
\begin{proof}[Proof of Proposition \ref{prop:nonlinear}]
For convex $\psi$ with $\psi(0)=0$, the supporting-line property gives $\psi(L)\ge \psi'_+(0)L$. Thus
\[
 x_G-x(L)=\frac{\psi(L)}{\Delta}\ge\frac{\psi'_+(0)L}{\Delta}
 \ge\frac{\psi'_+(0)R(L)}{\Delta}.
\]
Repeating the concavity inequalities in equations (\ref{eq:global_loss})--(\ref{eq:future_gain}) establishes sufficiency. Since sufficiently small feasible claims are recovered in full, the objective's right derivative at zero is
\[
 J'_+(0;E)=-\frac{\psi'_+(0)}{\Delta}H'(x_G)+F'(E).
\]
A positive derivative makes the grant suboptimal, proving necessity.\qedhere
\end{proof}

\paragraph{Why convexity cannot simply be deleted.}
To see the gap between a local and a global criterion, take a fully repayable claim $R(L)=L$ on $0\le L\le1$, linear current mission $H(x)=x$, linear later mission $F(E+R)=\kappa(E+R)$, and scale $x(L)=x_G-\psi(L)/\Delta$. Set $\Delta=1$ and use the increasing concave credit charge
\[
 \psi(L)=\frac{L}{1+L}.
\]
The net gain over a grant is $\kappa L-L/(1+L)$. Its right derivative at zero is $\kappa-1$, so a grant is locally preferred whenever $\kappa<1$. Yet at $L=1$, the gain is $\kappa-1/2$, strictly positive for $1/2<\kappa<1$. A grant can thus be locally optimal and globally dominated. The numbers here are a mathematical counterexample, not calibrated economic quantities. The linear mission function can be replaced by a sufficiently small strictly concave perturbation without changing these strict inequalities.

\section{Effort, credit priority, and contract implementation}
\subsection{Effort example: verification}
The borrower's effort problem is $\max_e\{e(v-L)-e^2/(2\alpha)\}$, leading to $e(L)=\alpha(v-L)$ when the optimum is interior. A success pays the investor $L$ and generates mission $h$, so objective (\ref{eq:effort}) is quadratic in $L$. Its derivative is
\[
 -h\alpha+\kappa\alpha(v-2L),
\]
which is strictly decreasing for $\kappa>0$. The grant is globally optimal if and only if its derivative at zero is nonpositive, namely $\kappa\le h/v$. When $\kappa=0$, the objective decreases in $L$ and the grant remains optimal. The example requires an admissible range with $L\le v/2$ so expected recovery is increasing in the promise, and $0<\alpha(v-L)<1$. It does not rely on a debt-capacity charge.

\subsection{The priority waterfall and why it changes the problem}
At arbitrary positive senior share $s$, equation (\ref{eq:senior}) determines the senior impact payment. Commercial payment in equation (\ref{eq:bankpayment}) depends on the remaining cash. Junior repayment in equation (\ref{eq:junior}) then depends on both prior payments. If the bank is guaranteed repayment, these equations collapse to $S+J=\min\{L,W-D\}$; legal priority alone then has no separate effect on total recovery for fixed $D$ and $W$. By contrast, when the commercial bank is risky, its advance may depend on the expected payment $P_B$ and hence on $s$. This feeds back into $x$ and into the recipient's participation condition. To evaluate a priority-choice theorem one must specify the full contracting set, price the bank's claim, and solve
\[
 \max_{L,s,D,x}\left\{H(x)+F(E+\EE[S+J])\right\}
\]
subject to $Kx=I+B$, $B=\EE[P_B]$ in present-value units, the payment waterfall, borrower acceptance, and any remaining debt covenants. This explicit nested problem demonstrates why a fixed-footprint argument cannot establish universal junior-first design once risk-based bank pricing is introduced.

\section*{Declarations and status}
\noindent\textbf{Data availability.} No quantitative dataset or econometric analysis was used. The institutional examples rely on public contract documents cited in the References; the computational checks are synthetic analytical stress tests.\\
\textbf{Funding.} No external project funding was received beyond institutional support from the author's affiliated organisations.\\
\textbf{Conflicts of interest.} The author declares no conflicts of interest.\\
\textbf{AI-assisted preparation.} ChatGPT (OpenAI) assisted with reviewing theoretical arguments, scrutinizing derivations and editing the manuscript. The author is responsible for the final content and should independently verify proofs and source descriptions before submission.

\end{document}